\documentclass[trackchanges,twocolumn]{aastex701}
\usepackage{graphicx}
\usepackage{dcolumn}
\usepackage{bm}
\usepackage{amsmath,amssymb,amsthm,mathrsfs,amsfonts,dsfont}
\newcommand{\ngg}{\mathrel{\not\gg}}
\usepackage{upgreek}
\usepackage[caption=false]{subfig}
\usepackage{booktabs}
\usepackage{siunitx}

\newcommand{\sjtuphytdli}{State Key Laboratory of Dark Matter Physics, Tsung-Dao Lee Institute \& School of Physics and Astronomy, Shanghai Jiao Tong University, Shanghai 200240, China}

\newcommand{\sjtuphy}{Shanghai Key Laboratory for Particle Physics and Cosmology, and Key Laboratory for Particle Physics, Astrophysics and Cosmology, Ministry of Education, Shanghai Jiao Tong University, Shanghai 200240, China}

\begin{document}

\title{Cosmological Parameter Inference from Large-Scale Structure via Sparse Precision Matrices}

\author[orcid=0000-0000-0000-0001,gname=Zehong,sname=Qiu]{Zehong Qiu}
\affiliation{\sjtuphytdli}
\affiliation{\sjtuphy}
\email{sjtu4973751@sjtu.edu.cn}  

\author[gname=Zhongxu, sname=Zhai]{Zhongxu Zhai} 
\email{zhongxuzhai@sjtu.edu.cn}
\affiliation{\sjtuphytdli}
\affiliation{\sjtuphy}
\affiliation{Waterloo Center for Astrophysics, University of Waterloo, Waterloo, ON N2L 3G1, Canada}
\affiliation{Department of Physics and Astronomy, University of Waterloo, Waterloo, ON N2L 3G1, Canada}

\correspondingauthor{Zhongxu Zhai}
\email{zhongxuzhai@sjtu.edu.cn}

\begin{abstract}

Accurate estimation of covariance matrix and its inverse, precision matrix, requires a large number of mock realizations and is crucial in cosmological inference using large-scale structure (LSS), especially when the length of the data vector \(p\) is large. Sparse precision matrix estimators from high-dimensional statistics, such as GLASSO and SCAD, offer a promising alternative by imposing structural regularization. Using two representative power spectrum covariance models in the LSS analysis with sparse precision matrices, we examine and evaluate those estimators directly through their impact on the parameter inference. We find that both GLASSO and SCAD remain capable of recovering the parameter posteriors even when the number of realizations \(n\) is smaller than \(p\), with a physics-informed structural constraint and an empirical correction for the regularization-induced reduction in the posterior volume. When \(n\gg p\), the regularized estimators approach the standard sample estimator. These results demonstrate that exploiting the matrix sparsity can substantially reduce the number of mock realizations required for cosmological observables with ever-increasing dimensionality.

\end{abstract}


\section{\label{sec:level1}Introduction}
The statistical analysis of cosmological large-scale structure (LSS) relies critically on the accurate estimation of the covariance matrix (CM) and its inverse, the precision matrix (PM). In modern galaxy surveys, cosmological parameters can be inferred from summary statistics, such as the power spectrum, under the assumption of an approximately multivariate Gaussian likelihood. Within this framework, PM enters directly into the likelihood function and therefore determines both the location and uncertainty of the parameter constraints. 

Traditionally, PM is indirectly obtained from CM, which is estimated either analytically from physical models (see e.g., \citet{sugiyama20,wadekar20}) or empirically from ensembles of mock catalogs. Analytic approaches are computationally efficient, but can be limited at linear scales \citep{feldman94, grieb16}. More realistic analyses often require CM that includes effects of nonlinear gravitational evolution, redshift space distortion (RSD), and so on. In practice, this is typically achieved using mock realizations and the standard sample covariance estimator is
\begin{equation}\label{eq:cm}
\hat{\Sigma}_S = \frac{1}{n-1}\sum_{m=1}^{n} 
(\mathbf{d}_m - \bar{\mathbf{d}})^\top
(\mathbf{d}_m - \bar{\mathbf{d}}),
\end{equation}
where $n$ is the number of realizations and $\mathbf{d}_{m}=(d_{1},...,d_{p})^\top$ denotes the data vector of the $m$-th realization. Although widely used, this estimator faces limitations. $\hat\Sigma_S$ becomes noisy when $n\ngg p$, the bias and error of its inverse thereby affect cosmological parameter constraints \citep{andytaylor13,DS13,andytaylor14,percival14}. As \(p\) approaches \(n\), the problem can be more severe. 
Many methods have been proposed in the literature, including but not limited to those in \citet{heavens00,eisenstein01,gaztanaga05,bun16,rie26,hartlap07,lw04,lw17,lw20,mohammad22,looijmans25,sellentin15,lam16,bj17,oliver18,carpool,paz15,pope08} to improve the robustness of the CM estimation. When $n<p$, those methods do not provide a reliable solution for cosmological parameter inference.

On the other hand, we note that PM can be estimated directly without the need for CM. 
Although inverse to each other, PM encodes conditional correlations between pairs of observables while CM reveals marginal correlations \citep{fan16}. For $\mathbf{d}\sim \mathcal N(\mu,\Omega^{-1}) $, \(d_i\) and \(d_j\) are independent given (\(d_t:t\neq i,j\)) is equivalent to \(\Omega_{ij}=0\). The column-by-column estimation method \citep{meinshausen06,cai11} and linear regression-based method \citep{ren15,nikhil} are mainly based on this relationship. Another commonly used method is through a penalized likelihood function:
\begin{equation}
    \hat{\Omega}=\mathop{\arg\min}_{\Omega \in \mathcal{S}_{++}^p} \left\{\mathrm{Tr}(\hat{\Sigma}_S \Omega)-\log{|\Omega|}+\mathcal{P}(\Omega) \right\},
    \label{eq:penalty}
\end{equation}
where $\mathcal{S}_{++}^p$ refers to $p \times p$ symmetric positive-definite matrices and the penalty term \(\mathcal{P}(\cdot)\) as a function of \(\Omega\) usually promotes sparsity. In particular, $\mathcal{P}(\cdot)=0 \Rightarrow \hat{\Omega}=\hat{\Sigma}_S^{-1}(\mathrm{if\ exist})$. Widely used convex penalty functions include the $L_1$ (lasso) penalty \(\mathcal{P}(\Omega)=\lambda ||\Omega||_1\) \citep{tibshirani96}, where \(\lambda\) is a tuning parameter, and concave function includes SCAD \citep{fan01,fan09}, etc. 
Since this method directly estimates the PM, it can also work even when \(n < p\) (similar to the estimation of CM using Equation~\ref{eq:cm}). In addition, these methods mainly focus on properties such as asymptotic efficiency, sparsity recovery, and so on.

The Stage-IV galaxy surveys, such as the Dark Energy Spectroscopic Instrument (DESI) \citep{desi24}, $Euclid$ \citep{euclid_overview} and $Roman$ \citep{Wang_2022}, will provide increasingly high-dimensional LSS measurements, with data vector length \(p\) reaching hundreds or even thousands. This growth demands either significantly more mock realizations or alternative PM estimation methods. Notably, for Fourier-space LSS observables, numerical simulations show that the PM exhibits substantial sparsity even when the corresponding CM is dense \citep{quijote,carpool,kitaura16}. By exploiting this sparse structure, we propose a new framework that applies sparse PM estimators based on Equation~\eqref{eq:penalty} to enable reliable parameter inference even in the regime $n<p$. 

We consider two representative covariance models to validate the proposed framework. In the subsequent sections, we present the results and conclude with a discussion. We demonstrate that our framework provides a practical route toward high-dimensional LSS analyses.

\section{\label{sec:level2}Data and covariance models}

We consider two representative models of the CM in this work. Model I is a dense CM over the range $[0.01,1]\mathrm{h/Mpc}$, with a structure broadly similar to that measured from \textit{Quijote} simulation suite \citep{quijote}. Model II is the CM for the power spectrum monopole and quadrupole over $[0.001,0.3] \mathrm{h/Mpc}$, obtained analytically from \texttt{COMET} \citep{comet,sanchez22}, which is also used in \citet{euclid_xcii} to study a related topic.
Although the two CMs have markedly different structures, their corresponding PMs are both sparse. The detailed formulation of the two models is described in Appendix~\ref{sec:appA}.

\begin{figure}[b]
\includegraphics{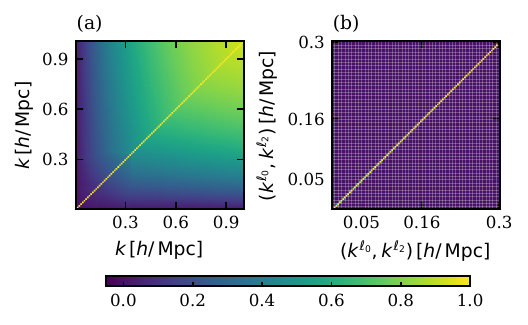}
\caption{\label{fig:correlation} Correlation matrix of Model I (a) and Model II (b). Note that the monopole and quadrupole are interleaved here (instead of the usual separate block arrangement), and the white grids on panel (b) indicate the boundaries between different \(k-\)bins.}
\end{figure}

We then generate the \(m-\)th dataset realization as
\begin{equation}
    \mathbf{d}_m = LX_m,
    \quad
    LL^\top=\Sigma
\end{equation}
where $L$ is the Cholesky factor of the population CM $\Sigma_I$ or $\Sigma_{II}$, and $X_m\sim\mathcal N(0,\mathbb{I})$. In the following process, \(\mathbf{d}_{m}\) is standardized by first subtracting the sample mean and then normalizing each component by its sample standard deviation. Therefore, we have
\begin{equation}
    \hat{\Sigma}_S={\hat{D}_S}^{\frac{1}{2}}\hat{R}_S\hat{D}_S^{\frac{1}{2}} ,\quad
    \hat{\Omega}={\hat{D}_S}^{-\frac{1}{2}}\hat{\omega}{\hat{D}_S}^{-\frac{1}{2}},
\end{equation}
where \(\hat{R}_S\) is the sample correlation matrix (Figure~\ref{fig:correlation}), $\hat{D}_S$ is the diagonal matrix, and \(\hat{\omega}\) is the corresponding matrix to be estimated---don't confuse it with the partial correlation matrix. In particular, $\hat{\omega}_S=\hat{R}_S^{-1}$ (if exist).   

\section{\label{sec:level3}Method}

\textbf{Assumption}. The largest scale ($k_{min}$) is conditionally independent for all other scales.

\textbf{Remark}. For Model I, \(\omega_{11}=1\). For Model II, \(\omega_{11}=(1-R_{12}^2)^{-1}\), since monopole and quadrupole share the same $k_{min}$.

We consider two sparse PM estimators: convex-penalized graphical lasso (GLASSO) \citep{friedman07}, implemented using the R package \texttt{huge} \citep{huge}; concave penalty smoothly clipped absolute deviation (SCAD) applied strictly off-diagonal, i.e.
\begin{equation}
    \mathcal{P}(\Omega)=\sum_{i\ne j}\mathrm{SCAD}_{\lambda,a}(|\Omega_{ij}|),
\end{equation}
where $a>2$ is also a tuning parameter. The first order derivative of SCAD penalty is given by \citet{fan09}
\begin{equation}
    \mathrm{SCAD}_{\lambda,a}^{'}(|x|)=\lambda\left\{ I(|x|
    \leq \lambda)+\frac{(a\lambda-|x|)_+}{(a-1)\lambda}I(|x|>\lambda)\right\},
\end{equation}
where $I(\cdot)$ denotes the indicator function. Throughout this work, we use $a=3.7$ as recommended---based on the argument of minimizing the Bayes risk---by \citet{fan01}. To accelerate computation convergence, the SCAD optimization is initialized using a nonlinear shrinkage estimator (hereafter skSCAD), using \texttt{GGMncv} and \texttt{nlshrink} \citep{ggmncv, nlshrink2016}. 

Given \(n\) independent and identically distributed \(\mathbf{d}_{m}\), we compute $\hat{\omega}$ directly using GLASSO and skSCAD over a pre-set grid \(\bm{\lambda}_{pre}\), with larger value imposing more sparsity. Each resultant estimate is rescaled such that $\hat{\omega}_{11}$ matches its deterministic expectation ($\hat{\omega}_{11}=1$ for Model I and $\hat{\omega}_{11}=(1-\hat{R}_{12}^2)^{-1}$ for Model II). The optimal \(\lambda\) is selected by minimizing Stein's loss \citep{stein1961} (up to an additive constant)
 \begin{equation}
     \mathcal{L}_{\text{Stein}}(\hat{{\Sigma}}_S, \hat{{\Omega}}) = \mathrm{Tr}(\hat{{\Sigma}}_S\hat{{\Omega}})-\ln{|\hat{{\Omega}}|},
 \end{equation}
 which prefers a smaller \(\lambda\) as $n$ increases. Notably, even if non-zero matrix entries are accurately estimated, setting an excessive number of off-diagonal entries to zero can systematically increase the determinant $|\hat{{\omega}}|$. This behavior follows from the Hadamard's inequality ($|{\omega}|\leq \prod_{i=1}^{p}\omega_{ii},\omega \in \mathcal{S}_{++}^p$) \citep{hadamard}. An artificially inflated determinant is expected to lead to an underestimation of parameter errors. To mitigate this bias, we propose a multiplicative correction factor \(f_c\) that scales the estimated matrix ($\hat{\omega} \to f_c\hat \omega$)
\begin{equation}
    f_c=1-\rho_0\cdot\frac{p}{p+n-1},
    \label{eq:fc}
\end{equation}
where \(\rho_0\) is the fraction of off-diagonal zeros, defined as $\rho_0\equiv\frac{\#\ of\ zero}{p(p-1)}$. More details are provided in the Appendix~\ref{sec:appB} to \ref{sec:appE}.

To evaluate the performance of the obtained $\hat{\Omega}$ in parameter inference, we specify two data models \(P (k|\bm\theta)\). For Model I, an empirical toy model is given by
\begin{equation}
    P_0(k|\bm\theta) =P_0(k|A,k_o,\alpha)=A\cdot \exp{\left(\frac{-k^\alpha}{k+k_0}\right)}.
    \label{eq:model1ps}
\end{equation}
For Model II 
\begin{equation}
    P_{0(2)}(k|\bm\theta) =P_{0(2)}(k|\omega_c,b_1,b_2,c_0,c_2),
\end{equation}
which models the redshift-space power spectrum at $z=0.5$ via the Effective Field Theory of Large-Scale Structure (EFTofLSS) \citep{Carrasco12,sz14, biasloop19}, also computed using \texttt{COMET} code. Assuming a Gaussian likelihood, we infer the parameters $\bm{\theta}$ from
\begin{equation}
\ln\mathcal{L}
\propto
\ln|\hat{\Omega}|
-
\Delta\mathbf{d}^{\top}\hat{\Omega}\Delta\mathbf{d},
\end{equation}
where
$
\Delta\mathbf{d}
=
P(\bm{\theta}_{pop})
+\mathbf{d}_{\mathrm{obs}}
-P(\bm{\theta}).
$
The population parameters $\bm{\theta}_{pop}$ and the prior distributions $\pi(\bm{\theta})$ are listed in Table~\ref{tab:params}. We sample the posterior using dynamical nested sampling as implemented in \texttt{dynesty} \citep{dynesty,dynesty_dns}.

\begin{table}[htbp]
\centering
\caption{Parameters for model I and model II, along with their `true' values and prior distributions.}
\label{tab:params}
\begin{tabular}{lcc}
\hline\hline
Parameter &   Value & Prior \\
\hline
\multicolumn{3}{l}{\textbf{Model I}} \\
$A$       & 573.39 & $\mathcal{U}(100, 1000)$ \\
$k_0$       & 0.023 & $\mathcal{U}(-0.2, 0.2)$   \\
$\alpha$       & 0.656 & $\mathcal{U}(-3, 3)$ \\
\hline
\multicolumn{3}{l}{\textbf{Model II}} \\
$\omega_c$       & 0.119 & $\mathcal{U}(0.09, 0.15)$   \\
$b_1$       & 2 & $\mathcal{U}(0, 4)$  \\
$b_2$       & 0.5 & $\mathcal{U}(-2, 2)$  \\
$c_0$       & -5 & $\mathcal{U}(-25, 25)$  \\
$c_2$       & 50 & $\mathcal{U}(-75, 75)$   \\
\hline
\end{tabular}
\end{table}

\section{\label{sec:level4}Results}
We consider different values of $p\in \{100,200,400\}$ with the ratio $n/p\in \{0.2,0.5,0.8,1.2,2,5,10\}$. In these sampling configurations, we generate the corresponding data and then compute the PM through GLASSO and skSCAD, respectively. To evaluate the performance of parameter inference, we adopt two standard metrics: Figure of Bias (FoB) and Figure of Merit (FoM), defined as follows

\begin{gather}
    \mathrm{FoB}=[(\hat{\bm\theta}_{ml}-\bm\theta_{pop})^\top \hat{\Sigma}_p^{-1}(\hat{\bm\theta}_{ml}-\bm\theta_{pop})]^{1/2}, \\
    \mathrm{FoM}=|\hat{\Sigma}_p|^{-1/2},
\end{gather}
where $\hat{\Sigma}_p$ is the CM of the posteriors, $\hat{\bm\theta}_{ml}$ denotes the maximum likelihood (and maximum a posteriori for uniform priors) point. Specifically, $(\hat{\Sigma}_p)_{3\times 3}$ for Model I and  $(\hat{\Sigma}_p)_{5\times 5}$ for  Model II. For comparison, we also present results from the population PM $\Sigma^{-1}$, the sample PM $\hat{\Sigma}_S^{-1}$, Hartlap- and Percival-corrected \footnote{See Equation~(56) of \citet{percival22}. We focus on precision matrix rescaling within a Gaussian likelihood rather than implementing the alternative Student-$t$ posterior.} sample PMs (hereafter H-Sample and P-Sample, respectively). 
For each configuration, we repeat the process with 91 independent simulation runs and report the mean and root-mean-square (rms) for the metrics\footnote{Note that in these simulations, we fix a single realization of the data vector and repeat the constructions of the CM or PM using independent sets of synthetic realizations to isolate the effect of the CM or PM only; a similar approach is adopted in \citet{rie26}.}.

\begin{figure*}[t]
\includegraphics{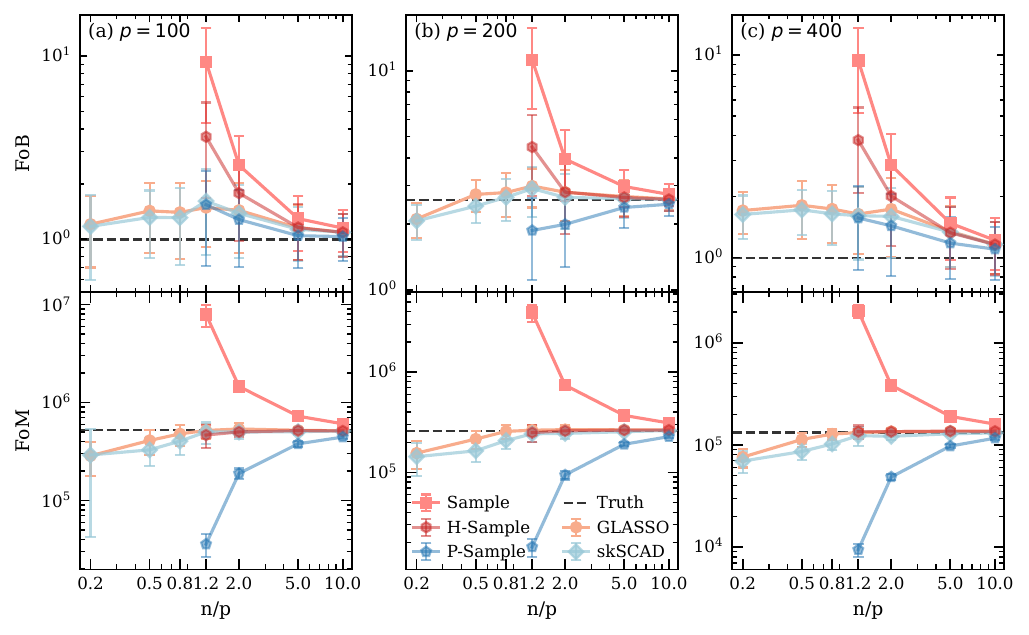}
\caption{\label{fig:dense} FoB (upper) and FoM (lower) of Model I as a function of the ratio $n/p$, using the standard sample PM (pink square), Hartlap-corrected sample PM (red hexagon), Percival-corrected sample PM (blue pentagon), GLASSO (orange circle), and skSCAD (cyan diamond) estimators. The dots and error bars are the mean and rms scatter from 91 simulation runs, respectively. The `true' values (black dashed line) are shown for reference. (a) p=100. (b) p=200. (c) p=400.}
\end{figure*}

Figure~\ref{fig:dense} presents the performance of Model I as a function of $n/p$, given different values of \(p\). H-Sample exhibits severe FoB at $n/p = 1.2$, whereas P-Sample remains well-behaved for $n/p > 1$. Three $\hat{\mathbf{\Sigma}}_S$-based estimators fail entirely for $n/p < 1$. On the other hand, GLASSO and skSCAD remain bounded and stable across all ratios. When $n/p > 2$, all estimators are basically consistent and converge to the benchmark truth (black dashed line). It is worth noting that although both sparse estimators and P-Sample can yield FoB values lower than the benchmark when $p = 200$, this suppression should not be interpreted as superior parameter recovery if it comes at the cost of inflated parameter uncertainties.

Turning specifically to the parameter uncertainties, H-Sample yields a relatively accurate posterior volume for all configurations with $n>p$ in our tests (unless $p=100$ and $n/p=1.2$ with a slightly smaller FoM). However, P-Sample exhibits a highly suppressed $\mathrm{FoM}$ for $n/p \le 2$. Both GLASSO and skSCAD likewise exhibit a suppressed FoM due to the correction factor $f_c$. This behavior is expected, as rescaling the PM downward inherently reduces the information entering the likelihood. Uncorrected matrices can produce inflated FoM values---which is something we don't want to happen since it can artificially overestimate the significance of the signal---especially in the regime $n/p\leq0.5$. As $n/p$ increases, $f_c\to 1$, and the FoM converges to the benchmark. Since skSCAD tends to include more zero elements than GLASSO (cf. \citet{cai11}), it needs a stronger $f_c$ correction and thus yields a slightly lower FoM. Given their comparable bias performance, GLASSO can provide a more balanced trade-off for $\Sigma_I$-like covariance structures.

\begin{figure*}[t]
\includegraphics{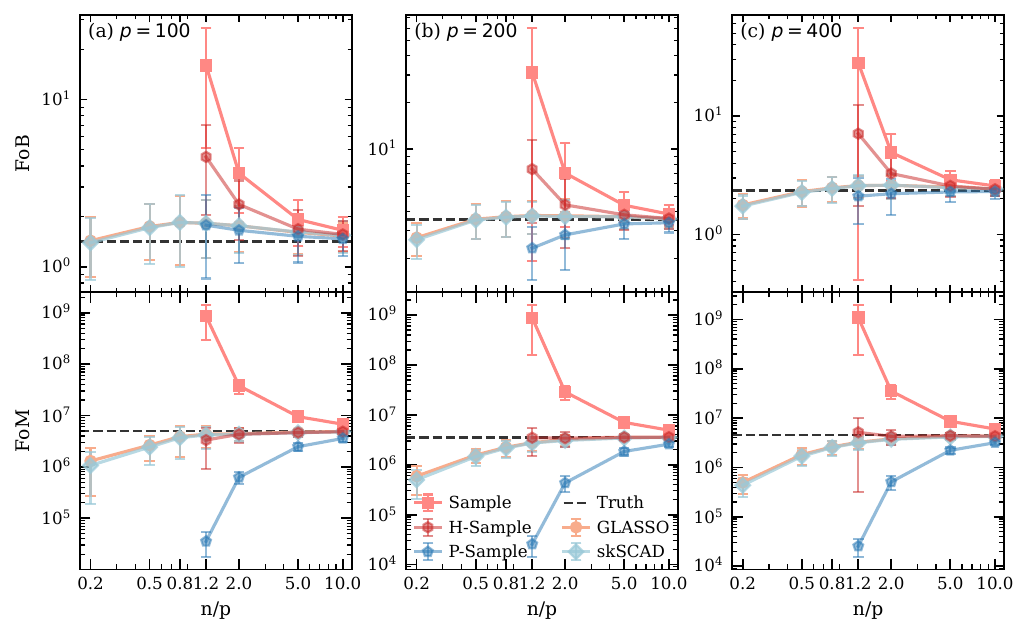}
\caption{\label{fig:diag} The same as Figure~\ref{fig:dense} but for Model II.}
\end{figure*}

 Figure~\ref{fig:diag} displays the results for Model II. While the overall trends are similar, we note two key differences: (1). GLASSO and skSCAD perform almost identically in mean and scatter because most elements of $R_{II}^{-1}$ are strictly equal to zero, whereas $R_{I}^{-1}$ contains small but non-zero off-diagonal elements. (2). For a large data vector $p=400$, sparse estimators maintain an FoB within approximately $1\sigma$ of the benchmark values, suggesting that these sparse regularizers excel when recovering intrinsically sufficiently sparse precision structures.

\section{\label{sec:level5}Discussion and conclusion}

This work proposes an application of the GLASSO-like regularized sparse PM estimators to study the cosmological parameter inference of LSS. Evaluated across both a monopole covariance model that includes non-Gaussian contributions and a monopole plus quadrupole covariance model for the galaxy power spectrum, our framework leverages a conditional independence assumption on $k_{min}$ and a post-hoc correction factor $f_c$. This combination enables a reliable recovery of the parameter posteriors with mild FoB, even deep in the regime $n < p$. Remarkably, both GLASSO and skSCAD at $n \sim p$ can outperform the Hartlap-corrected sample estimator—and achieve tighter parameter constraints than the Percival-corrected sample estimator—when those sample estimators are operating at $1 < n/p \le 2$. When $n/p \gg 1$, both estimators approach the unregularized sample estimator and their impact on parameter constraints becomes negligible, rendering regularization unnecessary when a large number of mock realizations are available.

Both GLASSO and SCAD yield positive-definite matrices with continuous eigenvalue spectra. Their underlying principle is simple: the penalty term encourages sparsity in the PM. Our comparative evaluation demonstrates that the convex GLASSO can provide a better balance of bias and uncertainty compared to the non-convex skSCAD method. A possible caveat might be that the $L_1$ penalty inevitably introduces a bias into the estimated nonzero entries. Nevertheless, we do not necessarily treat it as a drawback because this effect remains subdominant compared to the sampling noise associated with a finite \(n\) when $n \lesssim p$. While debiasing techniques such as adaptive lasso \citep{zou06} exist, we may anticipate mild improvement in parameter posterior recovery, as their design is primarily aimed at exact graph structure selection instead of parameter inference.
 
Previous work in high-dimensional statistics has focused primarily on the sparse pattern of PM, prioritizing element-wise matrix-norm losses. However, matrix-norm optimality does not guarantee optimal parameter inference; a matrix estimate A with a lower Frobenius norm loss than B, $||\hat\Omega_A-\Omega||_F<||\hat\Omega_B-\Omega||_F$, may still yield inferior posterior constraints. To bridge this gap, our framework introduces a physics-informed structural constraint at $k_{min}$ and an empirical correction factor $f_c$ to account for sparsity-induced reduction in posterior volume. These adjustments adapt statistical sparse estimation directly to the requirements of cosmological likelihoods. For a direct application of data-driven GLASSO in parameter inference without any structural assumptions, we refer to \citet{an19} as an example.

Towards practical analysis of CM or PM in complex observational survey data, relying on a single method is clearly insufficient. A promising avenue involves combining the sparse pattern of observables obtained by GLASSO with theoretical covariance modeling or spectral methods like the nonparametric eigenvalue-regularized covariance matrix estimator (NERCOME) \citep{lam16}.  Finally, for estimators without closed-form expressions for their moments, such as $\mathrm{E}(\hat{\Omega})$ and $\mathrm{Cov}(\hat{\Omega}_{ij},\hat{\Omega}_{kl})$, we advocate prioritizing the preservation of information relevant to cosmological parameters over exact matrix-level reconstruction. 

We note that our proposed method may not necessarily be the optimal and ultimate solution, but it demonstrates the capability to fully exploit the cosmological information with a limited number of simulations. And this may lead to another leap in the constraint on the fundamental parameters when more and higher order statistics are taken into account in the analysis, and we will leave such investigations in separate works.

\begin{acknowledgments}
We thank Xiaojun Mao and Will Percival for valuable suggestions and comments on the draft. 
This work is supported by NSFC (12373003), the National Key R\&D Program of China (2023YFA1605600), the China Manned Space Program with grant no. CMS-CSST-2025-A04 and the Office of Science and Technology, Shanghai Municipal Government (grant Nos. 24DX1400100, ZJ2023-ZD-001) and we acknowledge the generous sponsorship from Yangyang Development Fund. The computations in this paper were run on the Gravity Supercomputer at the Department of Astronomy, Shanghai Jiao Tong University.
\end{acknowledgments}



\appendix

\section{\label{sec:appA}Covariance matrix models}

For Model I, we construct the correlation matrix $R$ from the following analytical function for its lower-triangular elements:

\begin{equation}
R(k_i,k_{j<i})=\begin{cases}
    \frac{1}{10}\ln(1+100k_ik_j), & 0.01\leq k_i\ (\mathrm{h/Mpc})\leq0.1406\\
    1-(1+6.2k_ik_j)^{-1}, & 0.1406< k_i\ (\mathrm{h/Mpc})\leq 0.3303 \\
    1-\exp[-(1.5+k_i)k_j], & 0.3303<k_i\ (\mathrm{h/Mpc})\leq 1
\end{cases}
\end{equation}
where the subscript $1\leq i,j\leq p$. The remaining elements are filled by $R_{ii}=1$ and $R_{ij}=R_{ji}$. The diagonal variances are
\begin{gather}
    \sigma_{k_i}=\sqrt{\frac{2}{N_i}} P(k_i), \\
    N_i=4\pi k_i^2 \Delta k/(2\pi/L)^3, 
\end{gather}
where $\Delta k (:= k_{i+1}-k_i)$ is the interval over the $k$ range and we assume $L=1 (\mathrm{h^{-1}Gpc})$. The covariance matrix is then \((\Sigma_I)_{p\times p}=D^{1/2}RD^{1/2}\), with $D_{ij}=\sigma_{k_i}^2 \delta_{ij}$. Note that in this model, $P(k_i)$ takes the form of Equation~\ref{eq:model1ps}.

For Model II, we construct an analytical Gaussian covariance matrix utilizing the EFTofLSS framework implemented via the \texttt{COMET} emulator package. We generate the covariance matrix $\Sigma_{II}$ for the monopole ($\ell = 0$) and quadrupole ($\ell = 2$) components assuming a standard flat $\Lambda\text{CDM}$ fiducial cosmology (without neutrinos) with parameters set to the Planck 2018 measurements \citep{planck18}: $\omega_c = 0.11933$, $\omega_b = 0.02242$, $n_s = 0.9665$, $h = 0.6766$, and $A_s = 2.105 \times 10^{-9}$ at an effective redshift $z = 0.5$. The baseline bias and counterterm parameters are fixed to $b_1 = 2.0$, $b_2 = 0.5$, $c_0 = -5$, $c_2 = 50$, and $c_4 = 10$. The covariance is evaluated for an effective survey volume of $V = 3 \times 10^9\,(\mathrm{Mpc/h})^3$. The wavenumber space $k \in [10^{-3}, 0.3]\,\mathrm{h/Mpc}$ is discretized into $p/2$ linearly spaced bins, 
yielding a total data vector dimension of length $p$ using both multipoles. The Gaussian covariance elements and the multipoles of the power spectrum are computed, respectively, using \texttt{Pell\_covariance} and \texttt{Pell} module.

\section{\label{sec:appB}Precision matrix processing workflow} 

To illustrate the sequential transformation of the estimated PM within our framework, we consider two representative configurations: Model I evaluated using GLASSO with $\{p, n/p\} = \{100, 0.2\}$, and Model II evaluated using skSCAD with $\{p, n/p\} = \{400, 1.2\}$.

\begin{figure*}[t]
\centering
\includegraphics{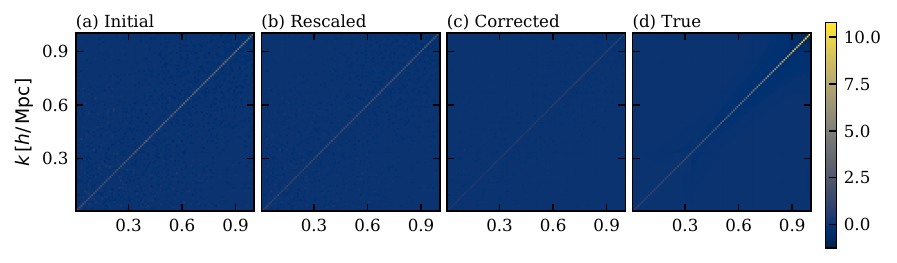}
\caption{\label{fig:process_dense}Precision matrix processing procedure for Model I with $\{p, n/p\} = \{100, 0.2\}$. (a) Initial estimated matrix by GLASSO. (b) Rescaled matrix after enforcing $\hat \omega_{11}=1$. (c) Corrected matrix after multiplying $f_c=0.375$. (d) Population matrix $\omega = R^{-1}$. The condition numbers of the estimated and population matrices are 269.3 and 629.2, respectively.}
\end{figure*}

\begin{figure*}[t]
\centering
\includegraphics{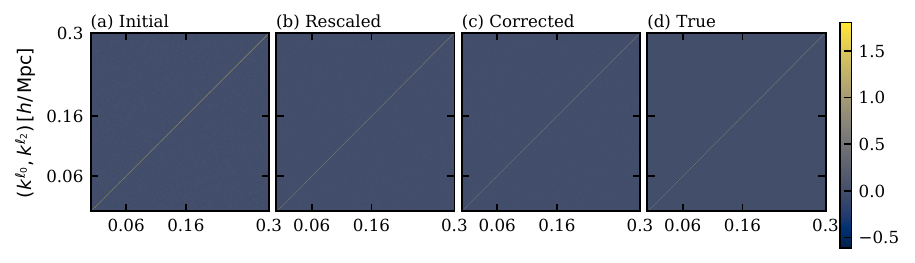}
\caption{\label{fig:process_diag}Precision matrix processing procedure for Model II with $\{p, n/p\} = \{400, 1.2\}$. (a) Initial estimated matrix by skSCAD. (b) Rescaled matrix after enforcing $\hat \omega_{11}=1.11$. (c) Corrected matrix after multiplying $f_c=0.842$. (d) Population matrix $\omega = R^{-1}$. The condition numbers of the estimated and population matrices are 11.8 and 2.2, respectively. }
\end{figure*}

Following the methodology outlined in Section~
\ref{sec:level3}, Figure~\ref{fig:process_dense} and Figure~\ref{fig:process_diag} display the precision matrices at three processing stages and, for comparison, the corresponding population matrix: (i) \textbf{Initial estimation:} The regularized PMs $(\hat{\omega}_{\mathrm{initial}})$  obtained from GLASSO or skSCAD for the sequence of tuning parameters
$\bm\lambda_{pre} = \{10^{-4}, 5\times10^{-4},10^{-3},5\times10^{-3},8\times10^{-3},0.01,0.02,0.03,0.04,0.05,0.06,0.07,0.08,0.1,0.15,0.2,0.25,0.3,0.5\}$. (ii) \textbf{Rescaled matrix:} The matrices ($\hat{\omega}_{\text{initial}}\to \hat{\omega}_{\text{rescaled}}$) resulting from anchoring the largest scale mode \(k_{min}\), enforcing a prescribed value for $\hat{\omega}_{11}$. (iii) \textbf{Empirically corrected matrix:} The final precision matrix ($\hat{\omega} = f_c \hat{\omega}_{\text{rescaled}}$) multiplied by the empirical factor $f_c$ to mitigate the overconfidence caused by induced matrix sparsity. (iv) \textbf{Population matrix:} The `true' matrix $\omega=R^{-1}$(inverse correlation matrix in Figure~\ref{fig:correlation}), shown for reference. Note that the optimal PM, i.e. with minimal Stein's loss, is selected after the rescaling step, which is also the matrix displayed.

\section{Selection and sensitivity of tuning parameter \(\lambda\)} 

The tuning parameter \(\lambda\) can adapt to the ratio
\(n/p\). As \(n/p\) increases, \(\lambda\) should decrease so that the
effect of regularization on parameter inference is reduced. Conversely,
when \(n/p\) decreases, a larger \(\lambda\) is desirable to suppress
the noise arising from finite samples. In either regime,
however, \(\lambda\) should not be so large that the information encoded
in the PM is substantially removed, e.g.
forcing nearly all off-diagonal elements to zero. Nor should it be
arbitrarily small, as the estimated matrix might remain ill-conditioned, hence making regularized estimators difficult to converge. 

\begin{figure}[t]
\centering
\includegraphics{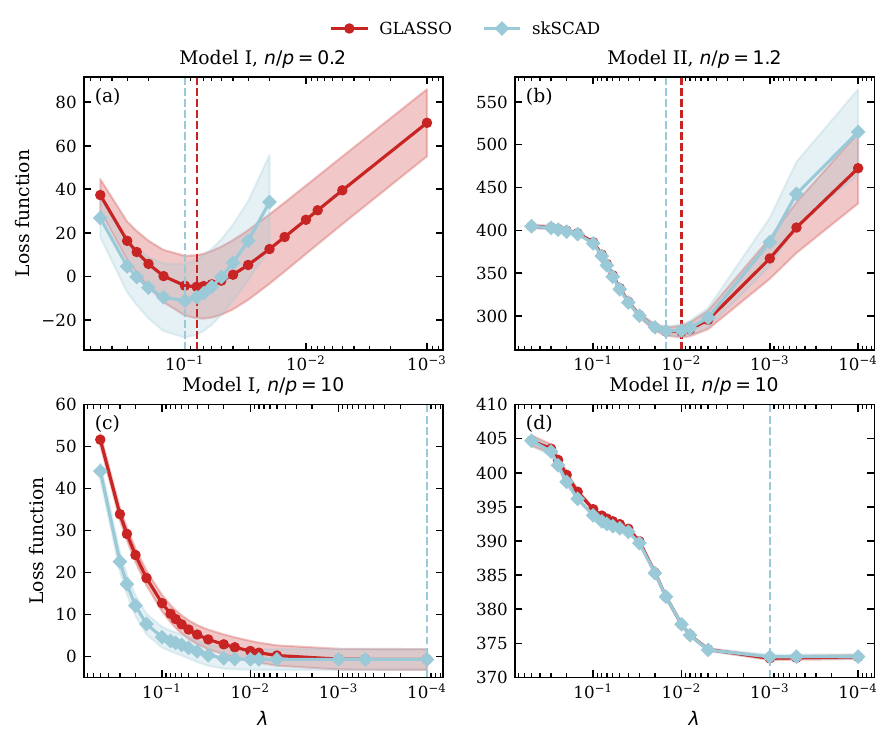}
\caption{\label{fig:loss_func}
Stein's loss as a function of the tuning parameter $\lambda$, evaluated
for the rescaled PM estimates. The vertical dashed line
indicates the selected value $\lambda_{select}$. The dots and shaded regions are mean and rms scatter from 96 simulation runs respectively. 
(a) Model I with
$\{p,n/p\}=\{100,0.2\}$. (b) Model II with
$\{p,n/p\}=\{400,1.2\}$. (c) Model I with
$\{p,n/p\}=\{100,10\}$. (d) Model II with
$\{p,n/p\}=\{400,10\}$.
}
\end{figure}

In this work, we use Stein's loss $\mathcal{L}_{\text{Stein}}$, also known as the likelihood loss,
as the criterion for selecting \(\lambda\). This loss function provides a
convenient way to balance the competing requirements of suppressing
finite-sample noise while retaining the relevant structure of the
precision matrix. Figure~\ref{fig:loss_func} shows $\mathcal{L}_{\text{Stein}}(\lambda)$ for the two configurations discussed in the preceding section,
together with a reference case of \(n/p=10\). Near the minimum, variation of the loss function is not very drastic, indicating that the
selection is not highly sensitive to small changes around \(\lambda_{select}\).
Consequently, the pre-set grid
\(\bm{\lambda}_{pre}\) can be relatively coarse while remain effective.

One question is why the selection is performed after the $k_{min}$-anchoring rescaling step as described above, rather than before. This is because selecting \(\lambda\) before rescaling often favors
relatively large values, producing excessively sparse PMs that are unsuitable for parameter inference. We note that such a selection is reasonable when the population PM is unknown a priori. However, it is not fully consistent
with our objective of preserving the information relevant to
cosmological observables. The post-rescaling selection instead
evaluates the candidate matrices in the form actually used in the
subsequent analysis.

Other parameter-tuning methods, such as cross-validation and
various information criteria \citep{gao12,kim12}, may provide useful alternatives.
Their capability will be assessed in future work by considering both
their computational cost and their performance in cosmological
parameter inference.

\section{Validity of the conditional independence assumption at $k_{min}$}

The population values $\omega_{11}$ for Model I (Table~\ref{tab:modelI_w11}) differ by only about \(0.1\%\) from the derived $\hat\omega_{11}=1$ under the conditional independence assumption at $k_{min}$. For the Hartlap-corrected standard estimator following an inverse-Wishart distribution, the variance of the diagonal element \citep{kaufman1967,press2005}
\begin{equation}
    \frac{\sigma^2(\hat\Omega_{11})}{\Omega_{11}^2}= \frac{\sigma^2(\hat\omega_{11}/ \hat{D}_{S,11})}{\omega_{11}^2/ D_{11}^2}=\frac{2}{n-p-4} \geq \frac{\sigma^2(\hat\omega_{11})}{\omega_{11}^2}.
    \label{eq:wishart}
\end{equation}
Suppose the standard deviation of $P_0(k_{min})$ is known exactly, to achieve an accuracy as small as $0.1\%$, it requires at least $n\sim 10^6$ for $p\sim \mathcal{O}(10^3)$. Thus, the systematic approximation error
introduced by this conditional independence assumption is negligible in the regime $n/p\leq10$.

For Model II, $\hat\omega_{11}$ is not entirely predetermined since it depends on the sample cross-correlation coefficient $\hat{R}_{12}$. As reported in Table~\ref{tab:modelII_w11}, the relative error of $\hat\omega_{11}$ is approximately $\frac{1.262-1.1607}{1.1607}\approx9\%$ in the worst configuration $(n,p)=(20,100)$, but rapidly decreases as $n/p$ increases. For comparison, Equation~\ref{eq:wishart} implies that an accuracy of $9\%$ requires at least $\sim350$ realizations assuming the conventional sample variance estimator. Therefore, the conditional independence assumption at $k_{\min}$ remains valid within acceptable tolerance bounds \citep{andytaylor13}.

We note that an exact estimation of $\omega_{11}$ is not the primary objective. Rather, $\omega_{11}$ serves as an anchor point for the rescaling step to ensure
$\mathrm{Tr}(\hat \omega)/\mathrm{Tr}(\omega)\sim \mathcal O(1)$. Subsequently, the optimal $\hat{\omega}(\lambda)$ selected via Stein's loss can be effectively used for parameter inference. Finally, we note that this assumption is grounded in standard cosmological perturbation theory, where the largest-scale modes are decoupled from one another. It may not hold when considering scale cuts with $k_{min}$ now low enough. 

\begin{table*}[t]
\renewcommand{\arraystretch}{1.25}
\centering
\caption{\label{tab:modelI_w11}
The $(1,1)$ element of the inverse correlation matrix for Model I. The `true' value (first row) $\omega_{11}$ exceed by approximately $0.1\%$ than the deterministic value $\hat\omega_{11}=1$.
}
\begin{tabular}{cccc}
\hline\hline
 & $p=100$ & $p=200$ & $p=400$ \\
\hline
\textbf{True} & 1.00087 & 1.00098 & 1.00129 \\
\hline
\textbf{GLASSO} & 1 & 1 & 1\\
\hline
\textbf{skSCAD} & 1 & 1 & 1\\
\hline
\end{tabular}
\end{table*}

\begin{table*}[t]
\renewcommand{\arraystretch}{1.25}
\centering
\caption{\label{tab:modelII_w11}
The $(1,1)$ element of the inverse correlation matrix for Model II. The `true' value is
$\omega_{11}=1.1607$ for all three data vector lengths $p$.
The remaining entries give the corresponding estimated values $\hat\omega_{11}\pm\sigma(\hat\omega_{11})$, over 96 realization runs, from
GLASSO for different ratios $n/p$. Note that GLASSO and skSCAD estimates are numerically identical within the precision shown.
}
\begin{tabular}{cccc}
\hline\hline
 & $p=100$ & $p=200$ & $p=400$ \\
\hline
\textbf{True} & 1.1607 & 1.1607 & 1.1607\\
\hline
\textbf{GLASSO} (\textbf{skSCAD})\\
$n/p=0.2$ & $1.262\pm0.269$&
$1.211\pm0.162$& 
$1.166\pm0.087$\\
$n/p=0.5$ & $1.184\pm0.133$& $1.180\pm0.094$& 
$1.168\pm0.060$\\
$n/p=0.8$ & $1.193\pm0.113$& $1.162\pm0.067$& 
$1.169\pm0.054$\\
$n/p=1.2$ & $1.180\pm0.088$& $1.167\pm0.054$& 
$1.160\pm0.036$\\
$n/p=2$   & $1.165\pm0.059$& $1.163\pm0.042$& 
$1.158\pm0.027$\\
$n/p=5$   & $1.161\pm0.040$& $1.166\pm0.027$& 
$1.164\pm0.020$\\
$n/p=10$  & $1.159\pm0.027$& $1.162\pm0.021$& 
$1.161\pm0.013$\\
\hline
\end{tabular}
\end{table*}

\section{\label{sec:appE}Heuristic motivation for the correction factor}

By Hadamard's Inequality, any symmetric positive-definite matrix $\omega$ satisfies $|\omega| \le \prod_{i=1}^p \omega_{ii}$, with equality holding if and only if $\omega$ is purely diagonal. Consequently, zeroing off-diagonal elements in sparse precision estimators (GLASSO and skSCAD)  are expected to inflate the determinant $|\hat{\omega}|$ systematically. In the likelihood-based Bayesian framework, an inflated determinant acts as an injection of precision, artificially shrinking the posterior volume and producing overconfident parameter bounds. The inferred maximum-likelihood parameters may also shift because the zero elements can change the relative weighting of the observables. Although an exact analytical expression for this resulting effect is non-trivial, $f_c \equiv 1  -\frac{\#\ of\ zero}{(p-1)(p + n - 1)}$ has the following desirable scaling properties and limiting behaviors:
\begin{enumerate}
    \item \textbf{Sparsity proportional scaling:} The correction scales linearly with the fraction of off-diagonal zeros $\rho_0$, ensuring $f_c = 1$ when no sparsity is imposed ($\rho_0 = 0$). Furthermore, $\rho_0$ can be counted directly without considering $\mathcal{P}(\Omega)$.
    \item \textbf{Large sample behavior:} In the regime of $n \gg p$, the ratio $p / (p + n - 1) \to 0$, yielding $f_c \to 1$ (even if \(\rho_0 \neq 0\) for the population precision matrix) as the sample covariance converges.
    \item \textbf{High dimensional damping:} In the regime $n \lesssim p$, $f_c < 1$ scales down $\hat\Omega$, expanding the effective covariance $(f_c \hat{\Omega})^{-1}$ to counteract artificial precision. In the extreme limit $n\ll p$, $\rho_0 \to 1$ and $p/(p+n-1) \to 1$, leading to $f_c\to 0^+$.
\end{enumerate}

Our test shows that this empirical factor performs well in terms of the parameter constraints given various configurations of $n$ and $p$.

\bibliography{sample701}{}
\bibliographystyle{aasjournalv7}



\end{document}